\documentclass[a4paper,USenglish,cleveref,nameinlink,autoref,thm-restate] {lipics-v2021}

\usepackage[inline]{enumitem}
\usepackage{xspace}

\usepackage{xcolor}
\definecolor{defblue}{rgb}{0.121,0.47,0.705}

\definecolor{cyan}{RGB}{70,150,170}

\definecolor{lightorange}{RGB}{255,200,120}

\newcommand{\successor}[1]{\textrm{next}(#1)}
\newcommand{\predecessor}[1]{\textrm{pred}(#1)}

\usepackage{tikz}
\usetikzlibrary{arrows.meta}

\DeclareTextFontCommand{\emph}{\color{defblue}\em}
\hypersetup{colorlinks=true,
    linkcolor=defblue,
    anchorcolor=defblue,
    citecolor=defblue,
    filecolor=defblue,
    menucolor=defblue,
    urlcolor=defblue,
    bookmarksopen=true,
    bookmarksopenlevel=2,
    bookmarksnumbered=true,
    plainpages=false
    }

\usepackage{apptools,thmtools}
\let\origrestatable=\restatable
\renewcommand{\restatable}[1][]{%
  \origrestatable[%
    \ifstrempty{#1}%
      {$\star$}%
      {\IfAppendix{\hyperref[#1]{$\star$}}{\hyperref[#1*]{$\star$}}}%
  ]%
}

\title{Planar Straight-line Dominance Drawings of st-Planar Graphs Always Exist}

\author{Patrizio Angelini}{John Cabot University, Rome, Italy}{pangelini@johncabot.edu}{https://orcid.org/0000-0002-7602-1524}{}
\author{Michael A. Bekos}{University of Ioannina, Ioannina, Greece}{bekos@uoi.gr}{https://orcid.org/0000-0002-3414-7444}{}
\author{Giuseppe {Di Battista}}{Universit\`a degli Studi Roma Tre, Rome, Italy}{giuseppe.dibattista@uniroma3.it}{https://orcid.org/0000-0003-4224-1550}{}
\author{Fabrizio Frati}{Universit\`a degli Studi Roma Tre, Rome, Italy}{fabrizio.frati@uniroma3.it}{https://orcid.org/0000-0001-5987-8713}{}
\author{Luca Grilli}{Universit\`a degli Studi di Perugia, Perugia, Italy}{luca.grilli@unipg.it}{https://orcid.org/0000-0002-2463-3772}{}
\author{Giacomo Ortali}{International Telematic University UNINETTUNO, Rome, Italy}{giacomo.ortali@uninettunouniversity.net}{https://orcid.org/0000-0002-4481-698X}{}

\authorrunning{P. Angelini, M. A. Bekos, G. Di Battista, F. Frati, L. Grilli, G. Ortali}

\Copyright{Patrizio Angelini, Michael A. Bekos, Giuseppe Di Battista, Fabrizio Frati, Luca Grilli, Giacomo Ortali}




\usepackage{todonotes}
\usepackage{cleveref}
\newtheorem{property}{Property}

\nolinenumbers 

\hideLIPIcs

\begin{document}

\maketitle

\begin{abstract}
An~$st$-planar graph is a directed acyclic graph with a unique source~$s$ and a unique sink~$t$ that admits a planar embedding in which~$s$ and~$t$ are incident to the outer face. A dominance drawing of an~$st$-planar graph maps vertices to points in the plane so that the geometry of the drawing represents the reachability between the vertices in the graph: There exists a directed path from a vertex~$u$ to a vertex~$v$ if and only if~$x(u)\leq x(v)$ and~$y(u)\leq y(v)$.

In this paper, we prove that every~$st$-planar graph admits a planar straight-line dominance drawing. This is a problem that has been investigated since the late 80's. Despite many research efforts, only restricted classes of~$st$-planar graphs are known to admit such drawings. Our approach builds upon one of such results, namely the existence of planar straight-line dominance drawings for~$st$-planar graphs without transitive edges [Di Battista, Tamassia, Tollis, SoCG '89].      
\end{abstract}

\section{Introduction}\label{sec:introduction}

Planar straight-line dominance drawings are among the most appealing types of drawings for directed acyclic graphs, because they combine the beauty of planarity with a visual encoding of the reachability between vertices. Namely, a \emph{planar straight-line dominance drawing}~\cite{DBLP:journals/dcg/BattistaTT92} of a directed graph~$G$ is a planar straight-line drawing~$\Gamma$ such that, for every pair of vertices~$u$ and~$v$, there is a directed path from~$u$ to~$v$ in~$G$ if and only if~$v$ \emph{dominates}~$u$ in~$\Gamma$, that is,~$x(u) \leq x(v)$ and~$y(u) \leq y(v)$.  Of particular interest in the study of planar straight-line dominance drawings are~\emph{$st$-planar graphs}: directed acyclic graphs with a unique source~$s$ and a unique sink~$t$ that admit a planar drawing in which~$s$ and~$t$ are incident to the outer face. Indeed, a directed acyclic graph~$G$ admits a planar straight-line dominance drawing if and only if the directed graph~$G^*$ obtained by connecting all the sources of~$G$ to a super-source~$s$ and all the sinks of~$G$ to a super-sink~$t$ is an~$st$-planar graph; then a planar straight-line dominance drawing of~$G$ can be obtained from one of~$G^*$ by removing~$s$,~$t$, and their incident edges; see our discussion in \Cref{sec:conclusions}.

Since their introduction in the late 80's~\cite{DBLP:conf/compgeom/BattistaTT89}, dominance drawings have originated a large body of literature. 
Special classes of~$st$-planar graphs have been proved to admit a planar straight-line dominance drawing: reduced~$st$-planar graphs~\cite{DBLP:journals/dcg/BattistaTT92}, where \emph{reduced} indicates that the graph does not contain transitive edges; series-parallel directed graphs~\cite{DBLP:journals/ijcga/BertolazziCBTT94};~$st$-planar 3-trees in which every stacking operation introduces two edges incoming into the new vertex,~$st$-planar graphs in which every vertex is adjacent to the sink, and~$st$-planar graphs in which no face has the left boundary that is a single edge~\cite{DBLP:conf/wads/AngeliniBBF0O25}. However, the general question whether \textit{every}~$st$-planar graph admits a planar straight-line dominance drawing has remained a classic and long-standing open problem. In this paper, we provide an affirmative answer to the problem.  Our construction further guarantees that, if the input~$st$-planar graph is equipped with a prescribed plane embedding, that is, it is an \emph{$st$-plane graph}, then such an embedding can be preserved in the resulting drawing. 

\begin{theorem} \label{th:main}
Every~$st$-plane graph admits a planar straight-line dominance drawing. 
\end{theorem}

The fact that the problem has remained open for more than forty years is in itself indicative of its difficulty. This is further corroborated by the results in~\cite{DBLP:conf/wads/AngeliniBBF0O25}, where it was proved that, unlike other types of planar straight-line drawings, planar straight-line dominance drawings with prescribed~$y$-coordinates do not always exist and dominance drawings cannot always be constructed via a contract-draw-expand inductive approach. 

\medskip\noindent{\bf Related results.} The construction of, not necessarily planar, dominance drawings of bipartite directed graphs has been studied in~\cite{DBLP:conf/cccg/ElGindyHLMRW93}. Universal point sets supporting dominance drawings have been studied in~\cite{DBLP:conf/analco/BannisterDE14}. Since most directed acyclic graphs do not admit a dominance drawing, \emph{weak dominance drawings}, in which if a directed path from a vertex~$u$ to a vertex~$v$ exists in the graph then~$v$ dominates~$u$, but the converse is not necessarily true, have been introduced in~\cite{DBLP:conf/gd/KornaropoulosT12a} and studied, also in higher dimensions, in~\cite{LiHZ17,LionakisOT21,ot-mddta-21,DBLP:journals/tcs/OrtaliT24}.

Dominance drawings are a special type of \emph{upward drawings}, in which every edge~$(u,v)$ is represented by a Jordan arc that is monotonically increasing in the~$y$-direction from~$u$ to~$v$. Unlike dominance drawings, it has long been known that every~$st$-planar graph admits an upward planar straight-line drawing~\cite{DBLP:journals/tcs/BattistaT88}. However, deciding whether a directed graph admits an upward (straight-line) planar drawing is NP-hard~\cite{DBLP:journals/siamcomp/GargT01}. Upward planar straight-line drawings might require exponential area~\cite{DBLP:journals/ijcga/BertolazziCBTT94,DBLP:journals/dcg/BattistaTT92,DBLP:journals/ijcga/Frati08}. Since some classes of directed graphs for which this area lower bound holds admit planar straight-line dominance drawings, the lower bound transfers to such drawings, as well.

Dominance drawings are closely related to partially ordered sets. The reachability relation of a directed acyclic graph is a partial order, and a dominance drawing in which vertices have distinct coordinates represents it as the intersection of two linear orders, namely the ones described by their~$x$- and~$y$-coordinates; hence, a dominance drawing exists if and only if this order has dimension at most two, which is the case for~$st$-planar graphs~\cite{BakerFR72}. In general, while recognizing partial orders of dimension at most two is polynomial, deciding whether the dimension is at most~$d$ is NP-complete for every~$d\geq 3$~\cite{Yannakakis82}. 

\medskip\noindent{\bf Organization.} The rest of the paper is organized a follows. In \cref{sec:preliminaries}, we introduce definitions and notation, and prove some preliminary results. In \cref{sec:algorithm}, we present an algorithm to construct a planar straight-line dominance drawing of any $st$-plane graph, thereby proving \cref{th:main}. Finally, in \cref{sec:conclusions}, we conclude by discussing how our results extend to general directed graphs.

\section{Preliminaries}\label{sec:preliminaries}

For a point~$p$ in the plane, denote by~$x(p)$ and~$y(p)$ its coordinates.

A \emph{drawing} of a graph assigns a distinct point in the plane to each vertex and a Jordan arc connecting the corresponding points to each edge. A drawing is \emph{straight-line} when all edges are depicted as straight-line segments, and \emph{planar} when edges do not intersect, except possibly at shared endpoints. Two planar drawings of a connected graph are \emph{plane-equivalent} if they induce identical clockwise orderings of the edges around every vertex, as well as identical clockwise orderings of vertices and edges along the boundary of the outer face. A \emph{plane embedding} is an equivalence class of planar drawings under this relation, and a \emph{plane graph} is a graph endowed with a plane embedding. Throughout the paper, planar drawings of a plane graph are assumed to belong to the equivalence class determined by its embedding. A \emph{face} corresponds to a connected component of the plane induced by a planar drawing; faces enclosed by the drawing are \emph{internal}, whereas the unbounded region is the \emph{outer face}. A vertex lying on the outer face is \emph{external}, while vertices not incident to it are \emph{internal}. When referring to faces of a plane embedding or a plane graph, we implicitly mean the faces of any planar drawing belonging to the corresponding equivalence class.

For a directed graph~$G$, the \emph{underlying graph} is the undirected graph obtained from~$G$ by ignoring the edge directions. A \emph{directed path}~$(v_0,v_1,\dots,v_n)$ is a directed graph whose underlying graph is a path and such that the edge~$(v_{i-1},v_i)$ is directed from~$v_{i-1}$ to~$v_i$, for~$i=1,\dots,n$. A \emph{directed cycle}~$(v_0,v_1,\dots,v_n,v_0)$ is a directed graph whose underlying graph is a cycle and such that the edge~$(v_{i-1},v_i)$ is directed from~$v_{i-1}$ to~$v_i$, for~$i=1,\dots,n$, and the edge~$(v_n,v_0)$ is directed from~$v_n$ to~$v_0$. Let~$G$ be a directed graph. We say that~$G$ is \emph{acyclic} if it contains no directed cycle. From here onwards, all considered graphs are acyclic. If a directed graph contains a directed path from a vertex~$v$ to a vertex~$w$ we write~$v\rightsquigarrow w$. The \emph{successors} (\emph{predecessors}) of a vertex~$v$ are the vertices~$w$ such that~$v\rightsquigarrow w$ (resp.\ $w\rightsquigarrow v$). The \emph{immediate successors} (\emph{predecessors}) of a vertex~$v$ are the vertices~$w$ such that there exists a directed edge from~$v$ to~$w$ (resp.\ from~$w$ to~$v$). Two vertices are \emph{incomparable} if there is no directed path connecting either vertex to the other. A \emph{topological ordering} of a directed graph~$G$ is a total order of the vertices of~$G$ such that each vertex precedes its successors. An edge~$(u,v)$ in a directed graph~$G$ is \emph{transitive} if there is a directed path from~$u$ to~$v$ in~$G-(u,v)$. A directed graph is \emph{reduced} if it contains no transitive edge. The \emph{reduced subdivision} of a directed graph~$G$ is the reduced directed graph~$H$ obtained from~$G$ by inserting a \emph{subdivision vertex} on each transitive edge. That is, each transitive edge~$(u,v)$ is replaced by a directed path~$(u,z,v)$; note that~$u$ and~$v$ are the only neighbors of~$z$ in~$H$ and are denoted by~$\predecessor{z}$ and~$\successor{z}$, respectively. Vertices of the reduced subdivision that are not subdivision vertices are called \emph{original}.

An \emph{$st$-planar graph} is a directed graph with one source~$s$ and one sink~$t$ that admits a plane embedding in which~$s$ and~$t$ lie on the outer face; this is called an \emph{$st$-plane embedding}. An \emph{$st$-plane graph} is an~$st$-planar graph equipped with an~$st$-plane embedding. For an~$st$-plane graph~$G$ and a vertex~$v$ in~$G$, let~$(v,u_1),\dots,(v,u_k)$ be the clockwise order of the edges outgoing from~$v$, starting at any edge incoming into~$v$ or at the outer face if~$v=s$. Then the \emph{clockwise} (\emph{counter-clockwise}) \emph{order} of the immediate successors of~$v$ is the order~$u_1,\dots,u_k$ (resp.\ $u_k,\dots,u_1$). Such orders are defined analogously for the immediate predecessors of~$v$.

\begin{figure}[t]
  \centering
    \includegraphics[page=1,scale=.8]{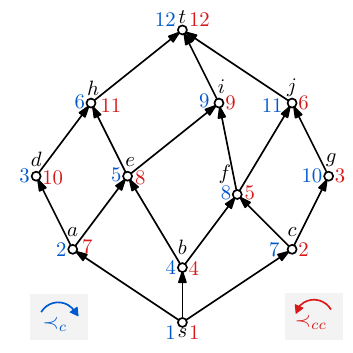}
  \caption{A reduced~$st$-plane graph~$H$; next to each vertex~$v$, the blue
    and red numbers are the positions of~$v$ in~$\prec_c$ and~$\prec_{cc}$, respectively.}
  \label{fig:orderings}
\end{figure}

The \emph{clockwise topological ordering}~$\prec_c$ of a reduced~$st$-plane graph~$H$ is the topological ordering of~$H$ defined by the following recursive procedure~\cite{DBLP:journals/dcg/BattistaTT92}, see \cref{fig:orderings}. The procedure takes as input a vertex~$v$ and returns as output a linear order of a set of vertices of~$H$. In the first call~$v=s$, and the output is the desired clockwise topological ordering~$\prec_c$ of the vertices of~$H$. The procedure uses a global counter, which is set to~$1$ before the first call. When the procedure is called on a vertex~$v$, such a vertex is assigned the current counter value, which is then incremented by~$1$. If~$v=t$, the call ends. Otherwise, the procedure considers the clockwise order~$u_1,u_2,\dots,u_k$ of the immediate successors of~$v$. When~$u_i$ is considered, the procedure is called on~$u_i$ (before~$u_{i+1}$ is considered) if and only if~$v$ is the last immediate predecessor of~$u_i$ in the counter-clockwise order of the immediate predecessors of~$u_i$.

The \emph{counter-clockwise topological ordering}~$\prec_{cc}$ of a reduced~$st$-plane graph~$H$ is defined analogously, with counter-clockwise replacing clockwise and vice versa in the description. With a slight overload of notation, we use~$\prec_c$ and~$\prec_{cc}$ to denote the described orderings, and we also write~$u \prec_c v$ and~$u \prec_{cc} v$ if a vertex~$u$ precedes a vertex~$v$ in~$\prec_c$ and~$\prec_{cc}$, respectively.

A \emph{dominance drawing} of a directed graph~$G$ is a drawing such that, for every pair of vertices~$u$ and~$v$, we have~$u\rightsquigarrow v$ in~$G$ if and only if~$x(u)\leq x(v)$ and~$y(u)\leq y(v)$. All dominance drawings constructed in this paper satisfy this property with strict inequalities in both coordinates. Therefore, we henceforth assume that every dominance drawing considered satisfies~$u\rightsquigarrow v$ if and only if~$x(u)< x(v)$ and~$y(u)< y(v)$, even when not explicitly specified. 

\subsection{Properties of Reduced Subdivisions}\label{sec:properties-subdivisions}

We now present two topological properties of reduced subdivisions that will be used later. Let~$H$ be a reduced subdivision of an~$st$-plane graph~$G$. Here and in the rest of the paper, the reduced subdivision of an~$st$-plane graph inherits the plane embedding of~$G$ in the obvious way. In the properties, the orderings~$\prec_c$ and~$\prec_{cc}$ are defined on~$H$.

\begin{property} \label{cl:s1}
Let~$z$ be a subdivision vertex of~$H$ and let~$v = \successor{z}$. Suppose that, for some vertex~$w$ of~$H$, we have~$z\prec_c w \prec_c v$ or~$z\prec_{cc} w \prec_{cc} v$. Then~$w\rightsquigarrow v$.    
\end{property}

\begin{figure}[t]
  \centering
  \begin{minipage}[b]{0.16\textwidth}
    \centering
    \includegraphics[page=1,width=\linewidth]{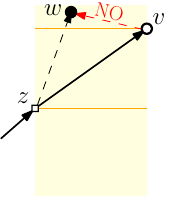}\\[2pt]
    \textbf{(a)}
  \end{minipage}\hfill
  \begin{minipage}[b]{0.16\textwidth}
    \centering
    \includegraphics[page=2,width=\linewidth]{figures/claims_9_10R.pdf}\\[2pt]
    \textbf{(b)}
  \end{minipage}\hfill
  \begin{minipage}[b]{0.16\textwidth}
    \centering
    \includegraphics[page=3,width=\linewidth]{figures/claims_9_10R.pdf}\\[2pt]
    \textbf{(c)}
  \end{minipage}\hfill
  \begin{minipage}[b]{0.16\textwidth}
    \centering
    \includegraphics[page=4,width=\linewidth]{figures/claims_9_10R.pdf}\\[2pt]
    \textbf{(d)}
  \end{minipage}\hfill
  \begin{minipage}[b]{0.16\textwidth}
    \centering
    \includegraphics[page=5,width=\linewidth]{figures/claims_9_10R.pdf}\\[2pt]
    \textbf{(e)}
  \end{minipage}\hfill
  \begin{minipage}[b]{0.16\textwidth}
    \centering
    \includegraphics[page=6,width=\linewidth]{figures/claims_9_10R.pdf}\\[2pt]
    \textbf{(f)}
  \end{minipage}
  \caption{ Illustrations for (a)--(c) \cref{cl:s1}, with~$z\prec_c w \prec_c v$,  (d)--(f) \cref{cl:s2}, with~$u\prec_c w \prec_c z$. Dashed arrows represent directed paths, ``NO'' marks a path that cannot exist or such that its end-vertices cannot coincide. (a), (b), (d), and (e) represent orderings~$\prec_{cc}$ that cannot happen, while (c) and (f) represent orderings~$\prec_{cc}$ ensured by \cref{cl:s1} and \cref{cl:s2}, respectively.}
  \label{fig:claims-9-10}
\end{figure}

\begin{proof}
See \cref{fig:claims-9-10}~(a)--(c) for an illustration. We first consider the case in which~$z\prec_c w \prec_c v$. Suppose, for a contradiction, that~$z\prec_{cc} w$. Since~$z\prec_c w$ and~$z\prec_{cc} w$, it follows that~$z\rightsquigarrow w$. Since~$(z,v)$ is the only edge outgoing from~$z$ in~$H$, either~$v=w$ or~$v\rightsquigarrow w$, which is a contradiction since~$w \prec_c v$, by hypothesis. This proves that~$w\prec_{cc} z$. Since~$v=\successor{z}$, we have that~$z\prec_{cc} v$, from which it follows that~$w\prec_{cc} v$. This, together with~$w \prec_c v$, implies the statement. The case in which~$z\prec_{cc} w \prec_{cc} v$ can be discussed in the same way, by replacing every~$\prec_{c}$ with~$\prec_{cc}$ and vice versa.
\end{proof}

\begin{property} \label{cl:s2}
Let~$z$ be a subdivision vertex of~$H$ and let~$u = \predecessor{z}$. Suppose that, for some vertex~$w$ of~$H$, we have~$u\prec_c w \prec_c z$ or~$u\prec_{cc} w \prec_{cc} z$. Then~$u\rightsquigarrow w$.   
\end{property}

\begin{proof}
The proof is symmetric to the one of \cref{cl:s1}; we present it for completeness. See \cref{fig:claims-9-10}~(d)--(f) for an illustration. We first consider the case in which~$u\prec_c w \prec_c z$. Suppose, for a contradiction, that~$w\prec_{cc} z$. Since~$w\prec_c z$ and~$w\prec_{cc} z$, it follows that~$w\rightsquigarrow z$. Since~$(u,z)$ is the only edge incoming into~$z$ in~$H$, either~$u=w$ or~$w\rightsquigarrow u$, which is a contradiction since~$u\prec_c w$, by hypothesis. This proves that~$z\prec_{cc} w$. Since~$u=\predecessor{z}$, we have that~$u\prec_{cc} z$, which implies that~$u\prec_{cc} w$. This, together with~$u \prec_c w$, implies the statement. The case in which~$u\prec_{cc} w \prec_{cc} z$ can be discussed in the same way, by replacing every~$\prec_{c}$ with~$\prec_{cc}$ and vice versa.
\end{proof}

\section{The Algorithm}\label{sec:algorithm}

\begin{figure}[tb]
\centering
\includegraphics[width=0.95\textwidth]{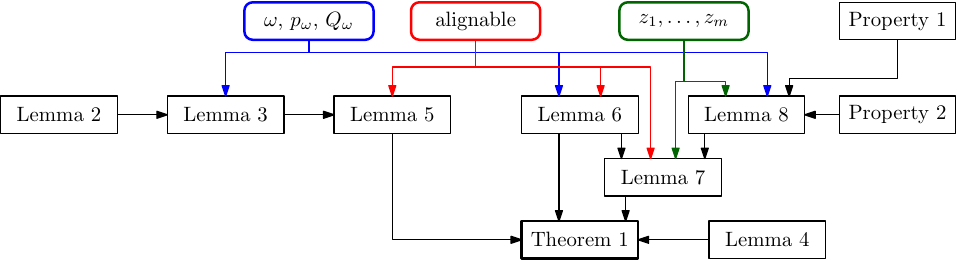}
\caption{Structure of the proof of \cref{th:main}; an arrow means ``is used by''.}
\label{fig:th-map}
\end{figure}

In this section, we prove \cref{th:main}. We start with an outline of the proof. \cref{fig:th-map} summarizes how the several concepts and lemmas used in the proof depend on each other.

We start by subdividing every transitive edge of the input~$st$-plane graph~$G$ with a single subdivision vertex, to obtain a reduced subdivision~$H$ of~$G$. This step is a natural one, in fact it is also taken in~\cite{DBLP:journals/dcg/BattistaTT92} in order to prove that every~$st$-plane graph admits a planar polyline dominance drawing with one bend per edge and with polynomial area. 

We aim to construct a straight-line dominance drawing of~$H$ in which every subdivision vertex is aligned with its two neighbors, as this drawing can be easily transformed into a planar straight-line dominance drawing of~$G$ (\cref{le:aligned-planar}). To this end, we first describe a generalization of the drawing algorithm by Di Battista et al.~\cite{DBLP:journals/dcg/BattistaTT92} for the construction of dominance drawings of reduced~$st$-plane graphs. In this generalization, one can assign a weight to each vertex. These weights determine an initial dominance drawing of~$H$ (\cref{le:same-orderings-dominance}) and allow each vertex~$v$ to move freely within a square whose bottom-left corner is at~$v$ and whose side length equals its assigned weight, while maintaining a dominance drawing~(\cref{le:positive-to-square}). 

The alignment of each subdivision vertex with its two neighbors can then be achieved provided that the straight-line segment between such neighbors cuts the interior of the square associated to~$v$ (\cref{le:alignable-aligned}). Thus, the problem reduces to assigning positive weights to the vertices of~$H$ such that every subdivision vertex satisfies this cutting property. We determine the weights first for the subdivision vertices, one at a time, and then for the original vertices. The key tool in this process (\cref{le:mod-2}) asserts that, if a set of subdivision vertices satisfies the required cutting property, it continues to do so if the weights are incremented by an arbitrary, sufficiently small, amount. To ensure that the next subdivision vertex satisfies the required cutting property (\cref{le:new-alignable}), we exploit the perhaps surprising property that, even before its weight is assigned, it is already aligned with its neighbors in a degenerate way: either it coincides with one of them, or all three vertices share a coordinate (\cref{le:aux}). Once weights have been assigned to all subdivision vertices, choosing sufficiently small positive weights for the original vertices completes the construction.

\subsection{Dominance Drawings of Reduced~$st$-Plane Graphs} \label{sec:dominance-reduced}

\begin{figure}[t]
  \centering
    \includegraphics[page=2,scale=.8]{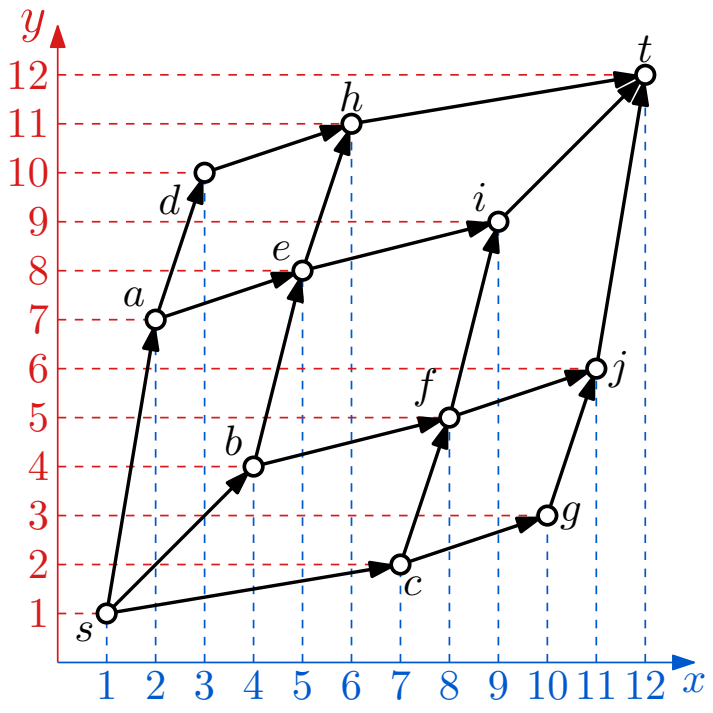}
  \caption{The DTT-drawing~$\Gamma_H$ of the graph~$H$ in \cref{fig:orderings}.}
  \label{fig:DTT}
\end{figure}

Let~$H=(V,E)$ be a reduced~$st$-plane graph. Di Battista et al.~\cite{DBLP:journals/dcg/BattistaTT92} proved that every straight-line dominance drawing of~$H$ is planar. Then they presented a simple algorithm to construct a straight-line dominance drawing~$\Gamma_H$ of~$H$: Assign to each vertex~$v$ an~$x$-coordinate equal to the position of~$v$ in the clockwise topological ordering~$\prec_c$ of~$H$ and a~$y$-coordinate equal to the position of~$v$ in the counter-clockwise topological ordering~$\prec_{cc}$ of~$H$. 
In the following, we refer to~$\Gamma_H$  as to the \emph{DTT-drawing} of~$H$, from the last names of the authors. See \cref{fig:DTT}. We observe that, for the algorithm by Di Battista et al.\ to result in a straight-line dominance drawing, the vertices do not even need to have~$x$- and~$y$-coordinates that coincide with their positions in the~$\prec_c$ and~$\prec_{cc}$: It suffices that the order of the vertices by increasing~$x$- and~$y$-coordinates are~$\prec_c$ and~$\prec_{cc}$, respectively. This is formalized in the following lemma.

\begin{lemma} \label{le:same-orderings-dominance}
Let~$\Gamma$ be a straight-line drawing of a reduced~$st$-plane graph~$H$ in which the vertices have increasing orders of~$x$- and~$y$-coordinates that coincide with~$\prec_c$ and~$\prec_{cc}$, respectively. Then,~$\Gamma$ is a planar dominance drawing of~$H$.
\end{lemma}

\begin{proof}
Let~$\Gamma_H$ be the DTT-drawing of~$H$. Consider a pair of vertices~$u$ and~$v$ of~$H$. 

Suppose first that~$u\rightsquigarrow v$ (the case in which~$v\rightsquigarrow u$ is analogous). Then we have~$x(u)<x(v)$ and~$y(u)<y(v)$ in~$\Gamma_H$, and hence~$u\prec_c v$ and~$u\prec_{cc} v$. Thus, we have~$x(u)<x(v)$ and~$y(u)<y(v)$ in~$\Gamma$, which correctly represents the existence of a directed path from~$u$~to~$v$~in~$H$.

Suppose next that~$u$ to~$v$ are incomparable. Then in~$\Gamma_H$ we have either (i)~$x(u)<x(v)$ and~$y(u)>y(v)$, or (ii)~$x(u)>x(v)$ and~$y(u)<y(v)$. Suppose the former, as the other case is analogous. It follows that~$u\prec_c v$ and~$v\prec_{cc} u$, which implies that~$x(u)<x(v)$ and~$y(u)>y(v)$ in~$\Gamma$. This correctly represents the incomparability between~$u$ and~$v$ in~$H$.

The planarity of~$\Gamma$ comes from~\cite{DBLP:journals/dcg/BattistaTT92}, where it is proved that every straight-line dominance drawing of a reduced~$st$-plane graph is planar.
\end{proof}

Let~$H=(V,E)$ be a reduced~$st$-plane graph and refer to \cref{fig:feasible}. A \emph{weight function}~$\omega:V\rightarrow \mathbb{R}_{\geq 0}$ for~$H$ is a function that assigns a non-negative real number to every vertex of~$H$. We say that~$\omega$ is \emph{positive} if it assigns a positive real number to every vertex of~$H$. For a vertex~$v$ in~$V$, its \emph{base point}~$p_\omega(v)$ is the point in the plane whose~$x$- and~$y$-coordinates are the sums of the weights of the vertices that precede it in~$\prec_c$ and~$\prec_{cc}$, respectively; that is,~$p_\omega(v)\equiv \left(\sum\limits_{u \prec_c v} \omega(u),\sum\limits_{u \prec_{cc} v} \omega(u)\right)$. The \emph{allowed square}~$Q_\omega(v)$ of~$v$ is the square with lower-left corner at~$p_\omega(v)$ and side~$\omega(v)$; the square is open, i.e., its boundary does not belong to~$Q_\omega(v)$, except that~$p_\omega(v)$ belongs to~$Q_\omega(v)$. We have the following.

\begin{lemma} \label{le:positive-to-square}
Let~$H$ be a reduced~$st$-plane graph and let~$\omega$ be a positive weight function for~$H$. Consider a straight-line drawing~$\Gamma$ of~$H$ which maps each vertex to any point in its allowed square. Then~$\Gamma$ is a planar dominance drawing of~$H$.
\end{lemma}
\begin{proof}
Consider any two vertices~$u$ and~$v$ of~$H$ such that~$u\prec_c v$. By definition, we have~$x(p_\omega(u))=\sum\limits_{w \prec_c u} \omega(w)$ and~$x(p_\omega(v))=\sum\limits_{w \prec_c v} \omega(w)\geq x(p_\omega(u))+\omega(u)$. Since~$\omega$ is positive and since the boundary of~$Q_\omega(w)$ does not belong to~$Q_\omega(w)$, except for~$p_\omega(w)$, we have that~$x(u)<x(p_\omega(u))+\omega(u)$. Together with~$x(v)\geq x(p_\omega(v))$, it follows that~$x(u)<x(v)$ in~$\Gamma$. Since~$\prec_c$ is a total order, we have that~$u\prec_c v$ if and only if~$x(u)<x(v)$. Similarly,~$u\prec_{cc} v$ if and only if~$y(u)<y(v)$ in~$\Gamma$. The statement then follows from \cref{le:same-orderings-dominance}.
\end{proof}

\subsection{Dominance Drawings of Reduced Subdivisions} \label{sec:dominance-transitive-reductions}

Let~$G$ be an~$st$-plane graph and let~$H$ be its reduced subdivision. We introduce two types of drawings of~$H$ that will be used for our proof.

\begin{figure}[t]
  \centering
  \begin{minipage}[b]{0.45\textwidth}
    \centering
    \includegraphics[page=1,width=\linewidth]{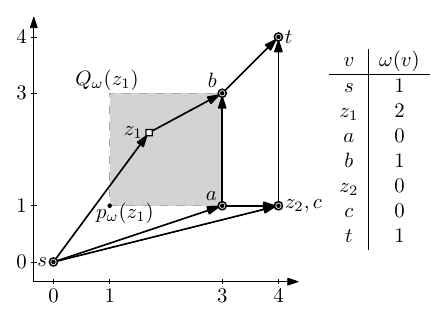}\\[2pt]
    \textbf{(a)}
  \end{minipage}\hfill
  \begin{minipage}[b]{0.45\textwidth}
    \centering
    \includegraphics[page=2,width=\linewidth]{figures/feasible_drawingsR.pdf}\\[2pt]
    \textbf{(b)}
  \end{minipage}
    \caption{Base points (black dots) for two weight functions~$\omega$ for a reduced~$st$-plane graph. Allowed squares for the subdivision vertices are shaded. The function in (a) is not positive, which causes~$p_\omega(z_2)$ to coincide with~$p_\omega(c)$. The function in (b) is positive, and thus results in a dominance~drawing.}
  \label{fig:feasible}
\end{figure}

First, let~$\omega$ be a (not necessarily positive) weight function for~$H$. A straight-line drawing~$\Gamma$ of~$H$ is~\emph{$\omega$-feasible} if: (i) each original vertex~$v$ lies at its base point~$p_\omega(v)$; and (ii) each subdivision vertex~$z$ lies at an internal point of its allowed square~$Q_\omega(z)$, if~$\omega(z)>0$, or at~$p_\omega(z)$, if~$\omega(z)=0$. 
Both drawings in \cref{fig:feasible} are~$\omega$-feasible; in \cref{fig:feasible}(a),~$\omega(z_2)=0$, thus~$z_2$ lies at~$p_\omega(z_2)$. An~$\omega$-feasible drawing is not necessarily a dominance drawing; it might not even be a drawing, strictly speaking, as some vertices might lie at the same point. However, if~$\omega$ is positive, then an~$\omega$-feasible drawing \mbox{is a planar dominance drawing, by \cref{le:positive-to-square}.}

Second, a straight-line dominance drawing of~$H$ is \emph{well-aligned} if each subdivision vertex lies on the straight-line segment between its two neighbors. The existence of a well-aligned straight-line dominance drawing of~$H$ is obviously a sufficient condition for the existence of a planar straight-line dominance drawing of~$G$, as observed in the following lemma.

\begin{lemma}\label{le:aligned-planar}
Suppose that the reduced subdivision~$H$ of an~$st$-plane graph~$G$ admits a well-aligned straight-line dominance drawing~$\Gamma_H$. Consider the drawing~$\Gamma_G$ of~$G$ obtained from~$\Gamma_H$ as follows. For each transitive edge~$(u,v)$ of~$G$ that is replaced by a path~$(u,z,v)$ in~$H$, remove the vertex~$z$ and replace the straight-line segments~$\overline{uz}$ and~$\overline{zv}$ with the straight-line segment~$\overline{uv}$. Then~$\Gamma_G$ is a planar straight-line dominance drawing of~$G$. 
\end{lemma}

\begin{proof}
By~\cite{DBLP:journals/dcg/BattistaTT92}, we have that~$\Gamma_H$ is planar. Since~$\Gamma_H$ is well-aligned, the subdivision vertex~$z$ for a transitive edge~$(u,v)$ of~$G$ lies on the segment~$\overline{uv}$. Hence, the segment~$\overline{uv}$ is composed of the two segments~$\overline{uz}$ and~$\overline{zv}$ of~$\Gamma_H$. Thus~$\Gamma_G$ is planar. Similarly,~$\Gamma_G$ respects the plane embedding of~$G$ since~$\Gamma_H$ respects that of~$H$. Moreover, the vertices of~$G$ have the same coordinates in~$\Gamma_G$ as in~$\Gamma_H$, and their reachability is the same in~$G$ and in~$H$, since each edge~$(u,v)$ of~$G$ corresponds in~$H$ either to the same edge  (if~$(u,v)$ is not transitive in~$G$) or to a directed path~$(u,z,v)$ (otherwise); thus~$\Gamma_G$ is a dominance drawing, since~$\Gamma_H$ is.
\end{proof}

Consider an~$\omega$-feasible drawing~$\Gamma_H$ of~$H$. A simple, yet fundamental, fact that we exploit is that, if a subdivision vertex~$z$ does not lie on the straight-line segment~$\overline{uv}$ between its two neighbors~$u$ and~$v$ in~$\Gamma_H$, it can be placed on~$\overline{uv}$ if~$\overline{uv}$ cuts the interior of the allowed square of~$z$. Formally, we say that~$z$ is \emph{alignable in~$\Gamma_H$} if~$\omega(z)>0$ and the straight-line segment~$\overline{uv}$ cuts the interior of~$Q_\omega(z)$. Note that, since~$u$ and~$v$ lie at~$p_\omega(u)$ and~$p_\omega(v)$ in~$\Gamma_H$, respectively, and since~$Q_\omega(z)$ has lower-left corner at~$p_\omega(z)$ and side~$\omega(z)$, the condition that~$z$ is alignable does not depend on the actual drawing~$\Gamma_H$ but only on~$\omega$, hence we can say that~$z$ is \emph{alignable for~$\omega$}, without referring to~$\Gamma_H$. Ensuring that subdivision vertices are alignable is a goal that is sufficient for our purposes, because of the following lemma.

\begin{lemma} \label{le:alignable-aligned}
Let~$\omega$ be a positive weight function such that every subdivision vertex is alignable for~$\omega$. Then~$H$ admits a well-aligned straight-line dominance drawing.     
\end{lemma}

\begin{proof}
Place each original vertex~$v$ of~$H$ at its base point~$p_\omega(v)$. Also, place each subdivision vertex~$z$ of~$H$ with neighbors~$u$ and~$v$ at an internal point of~$Q_\omega(z)$ on the straight-line segment~$\overline{uv}$. This point exists since~$z$ is alignable for~$\omega$. The resulting~$\omega$-feasible straight-line drawing of~$H$ is a dominance drawing by \cref{le:positive-to-square}, and is well-aligned by construction.
\end{proof}

We now prove that being alignable is a condition that is robust with respect to (sufficiently small) increases of weights for the vertices of the graph.

\begin{lemma} \label{le:mod-2}
Let~$S$ be a set of subdivision vertices of~$H$. Suppose that, for a weight function~$\omega$, all the subdivision vertices in~$S$ are alignable. Then there exists a real value~$\mu>0$ such that, for any weight function~$\delta$ such that~$\sum_w \delta(w)<\mu$, all the subdivision vertices in~$S$ are alignable for~$\omega'$, where~$\omega'(w)=\omega(w)+\delta(w)$, for every vertex~$w$ of~$H$.
\end{lemma}
\begin{figure}[t]
  \centering
  \begin{minipage}[b]{0.49\textwidth}
    \centering
    \includegraphics[page=1,width=\linewidth]{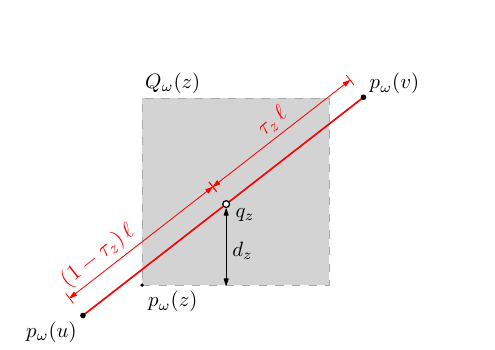}\\[2pt]
    \textbf{(a)}
  \end{minipage}\hfill
  \begin{minipage}[b]{0.49\textwidth}
    \centering
    \includegraphics[page=2,width=\linewidth]{figures/alignable_parameters.pdf}\\[2pt]
    \textbf{(b)}
  \end{minipage}
  \caption{Illustration for the proof of \cref{le:mod-2}.
    (a)~The segment~$\overline{p_\omega(u)p_\omega(v)}$ (red) and the point~$q_z$.
    (b)~With respect to~$\omega$, in~$\omega'$ every base point, as well as~$q_z$, moves up and to the right by less than~$d=\min_{z'\in S} d_{z'}$ (old positions in blue); the point~$q'_z$ stays in~$Q_{\omega'}(z)$.}
  \label{fig:persistence}
\end{figure}

\begin{proof}
Refer to \cref{fig:persistence}. For each subdivision vertex~$z$ in~$S$ with neighbors~$u$ and~$v$, let~$q_z$ be a point in the interior of~$Q_\omega(z)$ on the straight-line segment~$\overline{p_\omega(u)p_\omega(v)}$. This exists since~$z$ is alignable. Let~$0<\tau_z<1$ be such that~$q_z=\tau_z\cdot p_\omega(u) + (1-\tau_z)\cdot p_\omega(v)$. That is, once~$q_z$ is chosen,~$\tau_z$ is such that~$q_z$ is at distance~$(1-\tau_z)\,\ell$ from~$p_\omega(u)$ and~$\tau_z\,\ell$ from~$p_\omega(v)$, where~$\ell$ is the length of~$\overline{p_\omega(u)p_\omega(v)}$. Also, let~$d_z$ be the minimum distance between~$q_z$ and a side of~$Q_\omega(z)$ and let~$d=\min_z d_z$, where the minimum is over all the vertices~$z$ in~$S$. Let~$\mu=d$. Thus, the sum of the weight increases (when moving from~$\omega$ to~$\omega'$) of all the vertices in~$S$ is less than~$d$. Hence, for each vertex~$z$ in~$S$, we have~$x(p_{\omega}(z))\leq x(p_{\omega'}(z))< x(p_{\omega}(z))+d$ and~$y(p_{\omega}(z))\leq y(p_{\omega'}(z))< y(p_{\omega}(z))+d$; likewise, for the point~$q'_z=\tau_z\cdot p_{\omega'}(u) + (1-\tau_z)\cdot p_{\omega'}(v)$ we have~$x(q_z)\leq x(q'_z)< x(q_z)+d$ and~$y(q_z)\leq y(q'_z)< y(q_z)+d$. Since the side of~$Q_{\omega'}(z)$ is not smaller than the one of~$Q_{\omega}(z)$, it follows that~$q'_z$ is inside~$Q_{\omega'}(z)$, hence~$z$ is alignable. 
\end{proof}

Intuitively, each vertex of~$S$ has some room inside its allowed square, so sufficiently small increases in the total weight move every point by less than this room, preserving alignability.

\subsection{Determining Weight Functions} \label{sec:feasible-weight} 

We now prove that, for every~$st$-plane graph~$G$ with reduced subdivision~$H$, there exists a positive weight function~$\omega$ for~$H$ such that every subdivision vertex is alignable for~$\omega$. By Lemma~\ref{le:alignable-aligned}, this implies that~$H$ admits a well-aligned straight-line dominance drawing, and by Lemma~\ref{le:aligned-planar} this implies that~$G$ admits a planar straight-line dominance drawing.

In order to prove that, it suffices to prove that there exists a (not necessarily positive) weight function~$\omega$ such that every subdivision vertex is alignable for~$\omega$. Indeed, if we have such a weight function~$\omega$, we can then apply \cref{le:mod-2} with~$S$ containing all the subdivision vertices of~$H$ and with~$\delta$ that is a positive weight function, to obtain that~$\omega'$ is a positive weight function such that every subdivision vertex is alignable for~$\omega'$.

\begin{figure}[t]
  \centering
  \begin{minipage}[b]{0.2\textwidth}
    \centering
    \includegraphics[page=1,width=\linewidth]{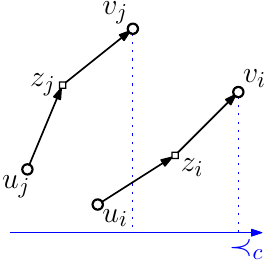}\\[2pt]
    \textbf{(a)}
  \end{minipage}\hfill
  \begin{minipage}[b]{0.2\textwidth}
    \centering
    \includegraphics[page=2,width=\linewidth]{figures/ordine_suddivisioneR.pdf}\\[2pt]
    \textbf{(b)}
  \end{minipage}\hfill
  \begin{minipage}[b]{0.3\textwidth}
    \centering
    \includegraphics[page=3,width=\linewidth]{figures/ordine_suddivisioneR.pdf}\\[2pt]
    \textbf{(c)}
  \end{minipage}
  \caption{The order~$z_1,\dots,z_m$; vertices are placed from left to right according to~$\prec_c$. (a)~$v_j\prec_c v_i$, hence~$z_i$ precedes~$z_j$.
    (b)~$v_i=v_j$ and~$u_i\prec_c u_j$, hence~$z_i$ precedes~$z_j$.
    (c)~The order~$z_1,\dots,z_5$ for the graph obtained from the one in \cref{fig:orderings} by adding the transitive edges between the vertices in positions~$(1,5)$,~$(4,9)$,~$(7,11)$,~$(5,12)$ and~$(8,12)$ of~$\prec_c$ (blue numbers in \cref{fig:orderings}).}
  \label{fig:subdivision-order}
\end{figure}

We define a total order~$z_1,\dots,z_m$ of the subdivision vertices of~$H$ as follows (see \cref{fig:subdivision-order}). For each subdivision vertex~$z_i$, let~$u_i:=\predecessor{z_i}$ and~$v_i:=\successor{z_i}$. Then~$z_i$ precedes~$z_j$ if (a)~$v_j\prec_c v_i$, or (b)~$v_i=v_j$ and~$u_i\prec_c u_j$. That is, subdivision vertices appear in reverse~$\prec_c$-order of their immediate successors and, when these coincide, in the same~$\prec_c$-order as their immediate predecessors. 

We construct a sequence~$\omega_0=0,\omega_1,\omega_2,\dots,\omega_m$ of weight functions such that, for~$i=0,1,\dots,m$: (H1)~the weight function~$\omega_i$ is positive on the vertices~$z_1,z_2,\dots,z_i$ and~$0$ on all other vertices of~$H$, and (H2)~the vertices~$z_1,z_2,\dots,z_i$ are alignable for~$\omega_i$. Then we can set~$\omega=\omega_m$, given that~$\omega(z_j)>0$, for~$j=1,\dots,m$, and~$z_1,z_2,\dots,z_m$ are alignable for~$\omega$.

The proof is by induction on the index~$i$ of the function~$\omega_i$. Since~$w_0=0$, we can use~$i=0$ as the base case. For the inductive case, we need to show how to construct~$\omega_{i+1}$ from~$\omega_i$, for any~$i=0,1,\dots,m-1$. Let~$z=z_{i+1}$, let~$u=u_{i+1}$, and~$v=v_{i+1}$. We apply \cref{le:mod-2} with~$\omega=\omega_i$ and~$S=\{z_1,z_2,\dots,z_i\}$ to get a value~$\mu>0$ for which it holds true that, for any weight function~$\delta$ such that~$\sum_w \delta(w)<\mu$, all the subdivision vertices in~$S$ are alignable for~$\omega'$, where~$\omega'(w)=\omega(w)+\delta(w)$, for every vertex~$w$ of~$H$.

We pick a real value~$d$ with~$0<d<\mu$ and define a weight function~$\delta$ such that~$\delta(z)=d$ and~$\delta(w)=0$ for every vertex~$w\neq z$ of~$H$. We then define~$\omega_{i+1}:=\omega'$. That is,~$\omega_{i+1}(z)=d$ and~$\omega_{i+1}(w)=\omega_i(w)$, for every vertex~$w\neq z$ of~$H$. Thus, the vertices~$z_1,z_2,\dots,z_i$ are alignable for~$\omega_{i+1}$, by \cref{le:mod-2}. We now prove the following lemma.

\begin{lemma} \label{le:new-alignable}
Vertex~$z$ is alignable for~$\omega_{i+1}$. 
\end{lemma}

Since~$\omega_{i+1}$ satisfies~(H1) by construction and since~$z_1,\dots,z_i$ are alignable for~$\omega_{i+1}$ by \cref{le:mod-2}, \cref{le:new-alignable} proves that~$\omega_{i+1}$ satisfies~(H2). To prove \cref{le:new-alignable}, we use \cref{le:aux}, which states a key property for the proof of \cref{le:new-alignable}: it describes how the base points of~$u$,~$z$, and~$v$ are placed with respect to~$\omega_i$, that is, when~$z$ still has weight~$0$. Since the proof of \cref{le:aux} is rather involved, we summarize its structure in \cref{fig:proof-map}.

\begin{lemma} \label{le:aux}
For the weight function~$\omega_i$, one of the following statements is true:
\begin{itemize}
\item{\bf (A)}~$p_{\omega_i}(z)$ coincides with~$p_{\omega_i}(u)$ or with~$p_{\omega_i}(v)$;
\item{\bf (B)}~$p_{\omega_i}(u)$,~$p_{\omega_i}(z)$, and~$p_{\omega_i}(v)$ all have the same~$x$-coordinate or all have the same~$y$-coordinate.  
\end{itemize}
\end{lemma}

\begin{proof}
For~$j=1,\dots,m$, since~$(u_j,z_j,v_j)$ is a directed path in~$H$, we have~$u_j\prec_c z_j\prec_c v_j$ and~$u_j\prec_{cc} z_j\prec_{cc} v_j$. In particular, we have~$u\prec_c z\prec_c v$ and~$u\prec_{cc} z\prec_{cc} v$. 

We now ``split''~$\omega_i$ into two weight functions,~$\omega^1_i$ and~$\omega^2_i$, defined as follows:
\begin{itemize}[topsep=2pt]
\item for every vertex~$w$ of~$H$ that is not among~$z_1,\dots,z_i$, we have~$\omega^1_i(w)=\omega^2_i(w)=0$;
\item for every vertex~$z_j$ with~$1\leq j\leq i$ such that~$v_j\neq v$ we have~$\omega^1_i(z_j)=\omega_i(z_j)$ and~$\omega^2_i(z_j)=0$;
\item for every vertex~$z_j$ with~$1\leq j\leq i$ such that~$v_j=v$ we have~$\omega^1_i(z_j)=0$ and~$\omega^2_i(z_j)=\omega_i(z_j)$.
\end{itemize}

Thus,~$\omega^2_i$ collects the weights of the subdivision vertices among~$z_1,\dots,z_i$ whose successor is~$v$, and~$\omega^1_i$ those of all the other ones; hence~$\omega_i=\omega^1_i+\omega^2_i$, and we can study the contributions of the two weight functions to the positions of~$u$,~$z$, and~$v$ separately. We first study the ``effect'' of~$\omega^1_i$ in \cref{cl:coincident}, and then the ``effect'' of adding~$\omega^2_i$ in Cases~1--4. 

\begin{claim}\label{cl:coincident}
Consider any vertex~$z_k$, with~$1\leq k\leq i+1$, such that~$v_{k}=v$. We have that~$p_{\omega^1_i}(z_k)$ coincides with~$p_{\omega^1_i}(v)$.
\end{claim}

\begin{figure}[tb]
\centering
\includegraphics[width=0.85\textwidth]{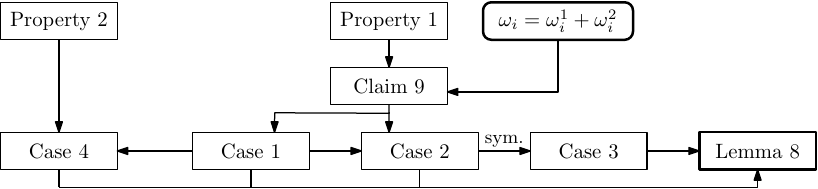}
\caption{Structure of the proof of \cref{le:aux}; an arrow means ``is used by''.}
\label{fig:proof-map}
\end{figure}

\begin{proof}
Consider any vertex~$z_j$ such that~$z_k\prec_c z_j \prec_c v$ or~$z_k\prec_{cc} z_j \prec_{cc} v$. We prove that~$\omega^1_i(z_j)=0$. By \cref{cl:s1} (applied with~$z=z_k$ and~$w=z_j$), we have that~$z_j\rightsquigarrow v$. Since~$v_j$ is the unique immediate successor of~$z_j$, it follows that either~$v_j=v$, which implies that~$\omega^1_i(z_j)=0$ by the definition of~$\omega^1_i$, or~$v_j \prec_c v$, which implies that~$j>i+1$ and hence that~$\omega^1_i(z_j)=\omega_i(z_j)=0$. Thus, every vertex~$z_j$ that is in-between~$z_k$ and~$v$ in at least one of~$\prec_c$ and~$\prec_{cc}$ has~$\omega^1_i(z_j)=0$. By the definition of~$\omega^1_i$, we also have~$\omega^1_i(z_k)=0$. This leads to the conclusion that~$p_{\omega^1_i}(z_k)$ coincides with~$p_{\omega^1_i}(v)$.   
Formally, by definition, we have~$x(p_{\omega^1_i}(v))=\sum\limits_{w \prec_c v} \omega^1_i(w)$, which is equal to~$\sum\limits_{z_j \prec_c z_k} \omega^1_i(z_j) + \omega^1_i(z_k) + \sum\limits_{z_k\prec_c z_j\prec_c v} \omega^1(z_j)$, given that~$\omega^1_i(w)\neq 0$ only if~$w=z_j$ for some~$1\leq j\leq m$. Out of the three addends, the first one is~$x(p_{\omega^1_i}(z_k))$, the second one is~$0$ since~$\omega^1_i(z_k)=0$ (given that~$v_{k}=v$), and the third one is~$0$ as we just proved that~$\omega^1_i(z_j)=0$ for all the vertices~$z_j$ such that~$z_k\prec_c z_j \prec_c v$. The proof that~$y(p_{\omega^1_i}(v))=y(p_{\omega^1_i}(z_k))$ is analogous. 
\end{proof}

By \cref{cl:coincident}, with respect to~$\omega^1_i$, the base point of~$z$ coincides with the one of~$v$; it remains to study the ``effect'' of~$\omega^2_i$. We distinguish four cases, which depend on the relative positions of~$u$ and~$v$ with respect to~$\omega^1_i$ (see \cref{fig:four-cases}); in each case, we show that statement (A) or statement (B) is satisfied. Recall that, if~$\omega^2_i(z_j)>0$, we have~$v_j=v$ and~$1\leq j\leq i$, by the definition of~$\omega^2_i$. By \cref{cl:coincident} (applied with~$k=j$), \mbox{we have that~$p_{\omega^1_i}(z_j)$ coincides with~$p_{\omega^1_i}(v)$.}

\begin{itemize}
    \item{\bf Case 1.} In this case, we have that~$x(p_{\omega^1_i}(u))<x(p_{\omega^1_i}(v))$ and~$y(p_{\omega^1_i}(u))<y(p_{\omega^1_i}(v))$. We prove that statement~(A) holds, namely that~$p_{\omega_i}(z)$ coincides with~$p_{\omega_i}(v)$. 
    
    First, we show that, in this case, no vertex~$z_j$ such that~$\omega^2_i(z_j)>0$ exists.  Suppose, for a contradiction, that such a vertex~$z_j$ exists. Since~$p_{\omega^1_i}(z_j)$ coincides with~$p_{\omega^1_i}(v)$, it follows that~$x(p_{\omega^1_i}(u))<x(p_{\omega^1_i}(z_j))$ and~$y(p_{\omega^1_i}(u))<y(p_{\omega^1_i}(z_j))$, and hence~$u\rightsquigarrow z_j$; since~$u_j$ is the unique immediate predecessor of~$z_j$, we have either~$u=u_j$ or~$u\rightsquigarrow u_j$. The former would imply the existence of two subdivision vertices,~$z_j$ and~$z$, with~$\predecessor{z_j}=\predecessor{z}=u$ and~$\successor{z_j}=\successor{z}=v$, and hence of two parallel transitive edges in~$G$, a contradiction. The latter would imply that~$u\prec_c u_j$, and hence that~$z$ comes before~$z_j$ in the order~$z_1,z_2,\dots,z_m$, which contradicts~$j\leq i$.
    
    Since no vertex~$z_j$ such that~$\omega^2_i(z_j)>0$ exists,~$p_{\omega^1_i}(w)$ coincides with~$p_{\omega_i}(w)$, for every vertex~$w$ of~$H$, hence~$p_{\omega_i}(z)$ coincides with~$p_{\omega_i}(v)$ and thus statement (A) is true. 

    \item{\bf Case 2.} In this case, we have that~$x(p_{\omega^1_i}(u))<x(p_{\omega^1_i}(v))$ and~$y(p_{\omega^1_i}(u))=y(p_{\omega^1_i}(v))$. We prove that statement~(B) holds, namely that~$p_{\omega_i}(u)$,~$p_{\omega_i}(z)$, and~$p_{\omega_i}(v)$ have the same~$y$-coordinate.
    
    Since~$u\prec_{cc} z \prec_{cc} v$, it follows that~$y(p_{\omega^1_i}(u))=y(p_{\omega^1_i}(z))=y(p_{\omega^1_i}(v))$. Consider any vertex~$z_j$ such that~$\omega^2_i(z_j)>0$. Since~$p_{\omega^1_i}(z_j)$ coincides with~$p_{\omega^1_i}(v)$, it follows that~$x(p_{\omega^1_i}(u))<x(p_{\omega^1_i}(z_j))$, and hence~$u\prec_c z_j$. There are two cases, depending on whether~$u\prec_{cc} z_j$ or~$z_j\prec_{cc} u$. As in Case~1, if~$u\prec_{cc} z_j$, we get a contradiction to the fact that~$G$ does not have two parallel transitive edges (if~$u=u_j$) or to~$j\leq i$ (if~$u\rightsquigarrow u_j$). Hence, there exists no vertex~$z_j$ such that~$\omega^2_i(z_j)>0$ and such that~$u\prec_{cc} z_j\prec_{cc} v$. 
    Differently from Case~1, it might happen that~$z_j\prec_{cc} u$. However, the existence of such a vertex~$z_j$ does not alter the value of~$y(p_{\omega^2_i}(v))-y(p_{\omega^2_i}(u))$. Namely, we have~$y(p_{\omega^2_i}(v))=\sum\limits_{z_j \prec_{cc} u} \omega^2_i(z_j) + \omega^2_i(u) + \sum\limits_{u\prec_{cc} z_j \prec_{cc} v}\omega^2_i(z_j)$. Out of the three addends, the first one is~$y(p_{\omega^2_i}(u))$, the second one is~$0$ since~$u$ is not a subdivision vertex of~$H$, and the third one is~$0$ as we just proved that~$\omega^2_i(z_j)=0$ for all the vertices~$z_j$ such that~$u\prec_{cc} z_j \prec_{cc} v$. It follows that~$y(p_{\omega^2_i}(v))= y(p_{\omega^2_i}(u))$. Since~$u\prec_{cc} z \prec_{cc} v$, we have that~$y(p_{\omega^2_i}(u))=y(p_{\omega^2_i}(z))=y(p_{\omega^2_i}(v))$, which together with~$y(p_{\omega^1_i}(u))=y(p_{\omega^1_i}(z))=y(p_{\omega^1_i}(v))$ implies~$y(p_{\omega_i}(u))=y(p_{\omega_i}(z))=y(p_{\omega_i}(v))$. Thus, statement (B) is true.  

\begin{figure}[t]
  \centering
  \begin{minipage}[b]{0.24\textwidth}\centering
    \includegraphics[page=1,width=\linewidth]{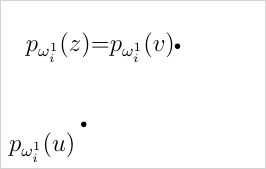}\\[2pt]\textbf{(1)}
  \end{minipage}\hfill
  \begin{minipage}[b]{0.24\textwidth}\centering
    \includegraphics[page=2,width=\linewidth]{figures/four_casesR.pdf}\\[2pt]\textbf{(2)}
  \end{minipage}\hfill
  \begin{minipage}[b]{0.24\textwidth}\centering
    \includegraphics[page=3,width=\linewidth]{figures/four_casesR.pdf}\\[2pt]\textbf{(3)}
  \end{minipage}\hfill
  \begin{minipage}[b]{0.24\textwidth}\centering
    \includegraphics[page=4,width=\linewidth]{figures/four_casesR.pdf}\\[2pt]\textbf{(4)}
  \end{minipage}
  \caption{The base points of~$u$,~$z$, and~$v$ with respect to~$\omega^1_i$ in Cases~1--4.}
  \label{fig:four-cases}
\end{figure}

    \item{\bf Case 3.} In this case, we have that~$x(p_{\omega^1_i}(u))=x(p_{\omega^1_i}(v))$ and~$y(p_{\omega^1_i}(u))<y(p_{\omega^1_i}(v))$. It can be proved, symmetrically to Case~2, that statement~(B) holds, namely that~$p_{\omega_i}(u)$,~$p_{\omega_i}(z)$, and~$p_{\omega_i}(v)$ have the same~$x$-coordinate.
        
    \item{\bf Case 4.} Finally, in this case, we have that~$x(p_{\omega^1_i}(u))=x(p_{\omega^1_i}(v))$ and~$y(p_{\omega^1_i}(u))=y(p_{\omega^1_i}(v))$. We prove that statement~(A) holds, namely that~$p_{\omega_i}(z)$ coincides with~$p_{\omega_i}(u)$.
    
    Since~$u\prec_c z \prec_c v$ and~$u\prec_{cc} z \prec_{cc} v$, it follows that~$x(p_{\omega^1_i}(u))=x(p_{\omega^1_i}(z))$ and~$y(p_{\omega^1_i}(u))=y(p_{\omega^1_i}(z))$. Suppose, for a contradiction, that there exists a vertex~$z_j$ such that~$\omega^2_i(z_j)>0$ and such that~$u\prec_c z_j \prec_c z$ or~$u\prec_{cc} z_j \prec_{cc} z$. By \cref{cl:s2} (with~$w=z_j$), it follows that~$u\rightsquigarrow z_j$. From this, a contradiction to the existence of such a vertex~$z_j$ can be derived exactly as in Case~1. 

    We now proceed as in Cases 2 and 3, but for both coordinates. Namely, by definition, we have~$x(p_{\omega^2_i}(z))=\sum\limits_{z_j \prec_c u} \omega^2_i(z_j) + \omega^2_i(u) + \sum\limits_{u\prec_c z_j \prec_c z}\omega^2_i(z_j)$. Out of the three addends, the first one is~$x(p_{\omega^2_i}(u))$, the second one is~$0$ since~$u$ is not a subdivision vertex of~$H$, and the third one is~$0$ as we just proved that~$\omega^2_i(z_j)=0$ for all the vertices~$z_j$ such that~$u\prec_c z_j \prec_c z$. We analogously get that~$y(p_{\omega^2_i}(u))=y(p_{\omega^2_i}(z))$. From~$x(p_{\omega^1_i}(u))=x(p_{\omega^1_i}(z))$ and~$x(p_{\omega^2_i}(u))=x(p_{\omega^2_i}(z))$, we get~$x(p_{\omega_i}(u))=x(p_{\omega_i}(z))$. Also, from~$y(p_{\omega^1_i}(u))=y(p_{\omega^1_i}(z))$ and~$y(p_{\omega^2_i}(u))=y(p_{\omega^2_i}(z))$, we get~$y(p_{\omega_i}(u))=y(p_{\omega_i}(z))$. Hence,~$p_{\omega_i}(u)$ coincides with~$p_{\omega_i}(z)$, and thus statement (A) is true.   
\end{itemize}
Thus, in each case, statement (A) or statement (B) is true, from which the lemma follows. 
\end{proof}

We now exploit \cref{le:aux} in order to prove \cref{le:new-alignable}. 

\begin{figure}[t]
  \centering
  \begin{minipage}[b]{0.28\textwidth}\centering
    \includegraphics[page=1,width=\linewidth]{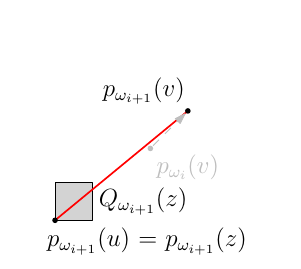}\\[1pt]\textbf{(a)}
    \includegraphics[page=2,width=\linewidth]{figures/lemma7_cases.pdf}\\[1pt]\textbf{(b)}
  \end{minipage}\hfil
  \begin{minipage}[b]{0.28\textwidth}\centering
    \includegraphics[page=3,width=\linewidth]{figures/lemma7_cases.pdf}\\[2pt]\textbf{(c)}
  \end{minipage}
  \caption{Illustration for the proof of \cref{le:new-alignable}. (a)~$p_{\omega_i}(z)$ coincides with~$p_{\omega_i}(u)$. (b)~$p_{\omega_i}(z)$ coincides with~$p_{\omega_i}(v)$. (c)~$p_{\omega_i}(u)$,~$p_{\omega_i}(z)$, and~$p_{\omega_i}(v)$ have the same~$x$-coordinate.}
  \label{fig:lemma7-cases}
\end{figure}

\begin{proof}[Proof of \cref{le:new-alignable}]
Recall that~$\omega_{i+1}(z)=d$ and~$\omega_{i+1}(w)=\omega_i(w)$, for every vertex~$w\neq z$. Since~$u\prec_c z\prec_c v$ and~$u\prec_{cc} z\prec_{cc} v$, we have that~$p_{\omega_{i+1}}(u)$ coincides with~$p_{\omega_i}(u)$, that~$p_{\omega_{i+1}}(z)$ coincides with~$p_{\omega_i}(z)$, and that~$p_{\omega_{i+1}}(v)\equiv \left(x(p_{\omega_i}(v))+d,y(p_{\omega_i}(v))+d\right)$.
We now distinguish four cases, according to the statements of \cref{le:aux}.

\begin{itemize}
    \item First, suppose that~$p_{\omega_i}(z)$ coincides with~$p_{\omega_i}(u)$ (first case of statement (A) of \cref{le:aux}). See \cref{fig:lemma7-cases}(a). Since~$p_{\omega_{i+1}}(z)$ coincides with~$p_{\omega_i}(z)$ and~$p_{\omega_{i+1}}(u)$ coincides with~$p_{\omega_i}(u)$, it follows that~$p_{\omega_{i+1}}(z)$ coincides with~$p_{\omega_{i+1}}(u)$, hence the allowed square~$Q_{\omega_{i+1}}(z)$ of~$z$ has its bottom-left corner at~$p_{\omega_{i+1}}(u)$. Since~$x(p_{\omega_{i+1}}(v))\geq x(p_{\omega_{i+1}}(u)) +d$ and~$y(p_{\omega_{i+1}}(v))\geq y(p_{\omega_{i+1}}(u)) +d$, we have that~$\overline{p_{\omega_{i+1}}(u)p_{\omega_{i+1}}(v)}$, as well as any straight-line segment between~$p_{\omega_{i+1}}(u)$ and a point above and to the right of~$p_{\omega_{i+1}}(u)$, \mbox{cuts the interior of~$Q_{\omega_{i+1}}(z)$.}  

    \item Second, suppose that~$p_{\omega_i}(z)$ coincides with~$p_{\omega_i}(v)$ (second case of statement (A) of \cref{le:aux}). See \cref{fig:lemma7-cases}(b). Since~$p_{\omega_{i+1}}(z)$ coincides with~$p_{\omega_i}(z)$ and thus~$p_{\omega_i}(v)$, since the side length of~$Q_{\omega_{i+1}}(z)$ is~$d$ and~$p_{\omega_{i+1}}(v)\equiv \left(x(p_{\omega_i}(v))+d,y(p_{\omega_i}(v))+d\right)$, it follows that~$Q_{\omega_{i+1}}(z)$ has its top-right corner at~$p_{\omega_{i+1}}(v)$. Hence~$\overline{p_{\omega_{i+1}}(u)p_{\omega_{i+1}}(v)}$, as well as any straight-line segment between~$p_{\omega_{i+1}}(v)$ and a point below and to the left of~$p_{\omega_{i+1}}(v)$, cuts the interior of~$Q_{\omega_{i+1}}(z)$.

    \item Third, suppose that~$x(p_{\omega_i}(u))=x(p_{\omega_i}(z))=x(p_{\omega_i}(v))$ (first case of statement (B) of \cref{le:aux}). See \cref{fig:lemma7-cases}(c). If~$y(p_{\omega_i}(u))=y(p_{\omega_i}(z))$ or~$y(p_{\omega_i}(z))=y(p_{\omega_i}(v))$, then the statement can be derived as in the first or second case, respectively, hence we can assume that~$y(p_{\omega_i}(u))<y(p_{\omega_i}(z))<y(p_{\omega_i}(v))$. Let~$r_1=y(p_{\omega_i}(z))-y(p_{\omega_i}(u))$ and~$r_2=y(p_{\omega_i}(v))-y(p_{\omega_i}(z))$. Also, let~$\ell_1$ be the vertical half-line starting at~$p_{\omega_{i+1}}(u)\equiv p_{\omega_i}(u)$ and passing through~$p_{\omega_{i+1}}(z)\equiv p_{\omega_i}(z)$. Moreover, let~$\ell_2$ be the horizontal line through~$p_{\omega_{i+1}}(z)$. Consider any straight-line segment~$s_\ell$ that: (i) is incident to~$p_{\omega_{i+1}}(u)$; (ii) is incident to a point above~$\ell_2$; and (iii) is such that a clockwise rotation around~$p_{\omega_{i+1}}(u)$ bringing~$\ell_1$ to overlap with~$s_\ell$ spans an angle larger than~$0$ and smaller than~$\arctan(\frac{d}{r_1})$. Then~$s_\ell$ cuts the interior of~$Q_{\omega_{i+1}}(z)$. Since the clockwise rotation around~$p_{\omega_{i+1}}(u)$ bringing~$\ell_1$ to overlap with~$\overline{p_{\omega_{i+1}}(u)p_{\omega_{i+1}}(v)}$ spans an angle~$\Theta=\arctan(\frac{d}{r_1+r_2+d})$, which is larger than~$0$ and smaller than~$\arctan(\frac{d}{r_1})$, we have that~$\overline{p_{\omega_{i+1}}(u)p_{\omega_{i+1}}(v)}$ cuts the interior of~$Q_{\omega_{i+1}}(z)$. 
    
    \item Finally, suppose that~$y(p_{\omega_i}(u))=y(p_{\omega_i}(z))=y(p_{\omega_i}(v))$ (second case of statement (B) of \cref{le:aux}). The discussion of this case is symmetric to the previous one.
\end{itemize}
This concludes the proof of the lemma.
\end{proof}

By construction,~$\omega_{i+1}$ is positive on~$z_1,z_2,\dots,z_i,z_{i+1}$  and~$0$ on all other vertices of~$H$ (hence~$\omega_{i+1}$ satisfies (H1)); also, by \cref{le:mod-2,le:new-alignable}, we have that the vertices~$z_1,z_2,\dots,z_i,z_{i+1}$ are alignable for~$\omega_{i+1}$ (hence~$\omega_{i+1}$ satisfies (H2)). This completes the induction. 

We can then set~$\omega=\omega_m$ to get that all the subdivision vertices~$z_1,z_2,\dots,z_m$ of~$H$ are alignable for~$\omega$, as requested. By means of \cref{le:mod-2}, we can construct a positive weight function~$\omega$ for~$H$ such that every subdivision vertex is alignable for~$\omega$. By Lemma~\ref{le:alignable-aligned}, this implies that~$H$ admits a well-aligned straight-line dominance drawing, and by Lemma~\ref{le:aligned-planar} this implies that~$G$ admits a planar straight-line dominance drawing, thus proving \cref{th:main}. 

\section{Conclusions}\label{sec:conclusions}

In this paper, we proved that every~$st$-plane graph admits a planar straight-line dominance drawing, closing a problem which has been investigated for almost 40 years. 

A consequence of our result is a linear-time algorithm to test whether a directed graph (possibly with multiple sources and sinks) admits a planar straight-line dominance drawing. This is perhaps surprising, given that testing whether a directed graph admits an upward planar straight-line drawing is NP-hard~\cite{DBLP:journals/tcs/BattistaT88,DBLP:journals/siamcomp/GargT01}. \mbox{We conclude the paper by presenting this algorithm.}

Let~$G$ be an~$n$-vertex directed graph. If it has more than~$3n-6$ edges, we conclude that it does not admit a planar straight-line dominance drawing. Otherwise, we test in~$O(n)$ time whether it is acyclic. In the negative case, we conclude that it does not admit a planar straight-line dominance drawing. In the positive case, we find in~$O(n)$ time the set~$S$ of its sources and the set~$T$ of its sinks. We insert edges from a new source~$s$ to all the sources in~$S$, and from the sinks in~$T$ to a new sink~$t$, obtaining a directed graph~$G^*$. Then we report that~$G$ admits a planar straight-line dominance drawing if and only if~$G^*$ is an~$st$-planar graph. Since whether~$G^*$ is an~$st$-planar graph can be tested in~$O(n)$ time~\cite{DBLP:journals/jacm/HopcroftT74}, the running time of the algorithm is~$O(n)$. Its correctness is implied by the following lemma.

\begin{lemma} \label{le:characterization}
Graph~$G$ admits a planar straight-line dominance drawing if and only if~$G^*$ is an~$st$-planar graph.
\end{lemma}

\begin{proof}
Suppose first that~$G^*$ is an~$st$-planar graph. By \cref{th:main}, it has a planar straight-line dominance drawing~$\Gamma^*$. Removing~$s$ and~$t$ and their incident edges from~$\Gamma^*$ results in a planar straight-line drawing of~$G$. This is also a dominance drawing, since, for any two vertices~$u$ and~$v$ of~$G$, a directed path from~$u$ to~$v$ exists in~$G$ if and only if it exists in~$G^*$. 

Suppose next that~$G$ admits a planar straight-line dominance drawing~$\Gamma$. Let~$\ell_s$ and~$\ell_t$ be horizontal lines below and above~$\Gamma$, respectively. From each source~$s_i$, draw a straight-line segment in the direction of the vector~$(-1,-1)$ until it reaches~$\ell_s$. This segment intersects~$\Gamma$ only at~$s_i$. Indeed, if it intersected an edge~$(u,v)$ at a point~$p\ne s_i$, then~we would have~$x(u)\leq x(p)<x(s_i)$ and~$y(u)\leq y(p)<y(s_i)$, where~$x(u)\leq x(p)$ and~$y(u)\leq y(p)$ follow from~$x(u)< x(v)$ and~$y(u)< y(v)$, respectively. Thus, the fact that~$\Gamma$ is a dominance drawing would imply~$u\rightsquigarrow s_i$, contradicting the assumption that~$s_i$ is a source. Symmetrically, draw a straight-line segment from each sink~$t_j$ in the direction of the vector~$(1,1)$ until it reaches~$\ell_t$; these segments intersect~$\Gamma$ only at~$t_j$. Since they are all parallel, all these segments do not intersect each other. We can now place~$s$ and~$t$ at any points below~$\ell_s$ and above~$\ell_t$, respectively, and complete the drawing of the edges incident to them by connecting~$s$ and~$t$ to the intersection points on the corresponding lines. This gives a planar drawing of~$G^*$ in which~$s$ and~$t$ are incident to the outer face. 
\end{proof}

\bibliography{bibliography}

\subsection*{AI Statement} The main result of this paper was obtained via a major contribution of ChatGPT (OpenAI, GPT-6 Astra, ``very high'' reasoning effort). Starting from notes developed by the authors over the last 5 years, containing approaches, ideas and solutions to special cases of the problem considered in this paper, ChatGPT derived a solution, wrote a sketch of the arguments, and formalized the proof in Lean~4. The authors then worked towards understanding, refining, and completing the arguments, and rewrote the paper entirely (with little help from AI) with human-readable proofs. The authors take full responsibility for the content of the paper.
\end{document}